\documentclass[10pt,conference]{IEEEtran}

\usepackage{amsmath}
\usepackage{booktabs}
\usepackage{float}
\usepackage{url}
\usepackage{tikz}
\usepackage{graphicx}
\usepackage{stfloats}
\usepackage{algorithm}
\usepackage{algpseudocode}
\usepackage{pifont}
\usepackage{enumitem}
\usepackage{xcolor}\usepackage[normalem]{ulem}
\usepackage[most]{tcolorbox}
\newtcolorbox{summarybox}{enhanced,breakable, colback=black!4, colframe=black!55, boxrule=0.5pt, arc=1.5pt,
  left=5pt, right=5pt, top=4pt, bottom=4pt, boxsep=0pt, before skip=8pt, after skip=6pt}
\algrenewcommand\algorithmicrequire{\textbf{Input:}}
\algrenewcommand\algorithmicensure{\textbf{Output:}}
\usepackage[compact]{titlesec}
\titlespacing*{\section}{0pt}{3pt plus 1pt minus 1pt}{1pt}
\titlespacing*{\subsection}{0pt}{2pt plus 1pt minus 1pt}{1pt}

\begin{document}
\bstctlcite{IEEEexample:BSTcontrol}
\title{Feedback-Driven Reasoning for Execution-Free Code Evaluation}
\author{
\IEEEauthorblockN{Salma Roshdy Aly}
\IEEEauthorblockA{\textit{University of Windsor}\\
Windsor, Ontario, Canada\\
ali9o@uwindsor.ca}
\and
\IEEEauthorblockN{Hussein Assaf}
\IEEEauthorblockA{\textit{University of Windsor}\\
Windsor, Ontario, Canada\\
assafh@uwindsor.ca}
\and
\IEEEauthorblockN{Ziad Kobti}
\IEEEauthorblockA{\textit{University of Windsor}\\
Windsor, Ontario, Canada\\
kobti@uwindsor.ca}
}
\maketitle
\begin{abstract}
Reference-free evaluation using large language models (LLMs) 
offers a practical alternative to execution-based code 
correctness assessment, particularly when test suites, 
reference implementations, or execution environments are 
unavailable. However, existing LLM judges rely predominantly 
on their interpretation of candidate programs, making them 
susceptible to overlooking subtle functional defects. 
Inspired by perceptual decision-making and top-down program 
comprehension, we introduce the TopDown method (TDM), a 
training-free approach that augments existing LLM code judges 
with specification-driven evidence. TDM separates the 
derivation of expected program behavior from the simulation 
of candidate implementations through specialized agents. 
Specification-only agents generate concrete inputs and 
predict their expected outputs, while code-tracing agents 
infer the corresponding program outputs without execution. 
Disagreements trigger a feedback mechanism that reassesses 
both predictions and observations. Persistent discrepancies 
are subsequently weighted according to their estimated 
reliability and incorporated into the judge's original 
verdict. Preliminary experiments on HumanEvalPack across 
six programming languages and MBPP+, using two open-weight 
LLM families, demonstrate improvements in Kendall's $\tau$ 
of 12--19\% and 10--23\%, respectively, over standalone 
judging. TDM achieves statistically significant ranking 
improvements in 11 of 12 comparisons against standalone 
judging, self-consistency, and conventional multi-agent 
judging. Furthermore, compared with MCTS-Judge, TDM achieves 
higher pairwise accuracy across all four model--benchmark 
configurations while consuming approximately one-sixth of 
its generated tokens. TDM also achieves statistically 
significant improvements in Matthews correlation coefficient 
(MCC) for Qwen-7B, while no statistically significant 
differences are observed for Llama-8B. These findings suggest 
that incorporating independently derived behavioral 
expectations can improve the effectiveness and computational 
efficiency of execution-free LLM code evaluation. Our 
replication package is available upon request
\end{abstract}

\begin{IEEEkeywords}
LLM-as-a-Judge, Code Correctness,
Reference-Free Evaluation, Multi-Agent Reasoning,
Execution-Free Evaluation, Program Comprehension
\end{IEEEkeywords}

\section{Introduction}
\label{sec:intro}

As LLMs take on more of the implementation work, they are also being asked to evaluate it \cite{Studying-Quality-Improvements}. Most evaluation of generated code still relies on test suites, reference solutions or similarity to a reference~\cite{llm-swe-road-ahead}. Reference-free judges such as ICE-Score~\cite{ice-score} and CodeJudge~\cite{codejudge} need none of these. They ask a model to read a candidate program and decide whether it meets its intent~\cite{llm-swe-road-ahead}. Judging code without running it is a code comprehension task: the judge must follow what the program does and compare it with what it should do~\cite{CRUXEval, CodeGlance}. A judge, however, has only one source of information which is its own reading of the code. It can miss small mistakes: plain judges fail to separate correct solutions from minimally mutated ones~\cite{Semantic-vs-Structural-Signals}, and they tend to return a verdict even when they have no grounds for it~\cite{When-Is-a-Multi-Agent-Code}. Usual remedies make the model reason more. Self-consistency averages sampled verdicts~\cite{IdentityChain}, multi-agent judging has several agents trace and debate the program, and MCTS-Judge searches over judging steps~\cite{MCTS-Judge}.

Perceptual decision making offers a different model. Higher brain areas send a top-down expectation of what should be perceived, sensory areas return noisy bottom-up evidence, and the decision accumulates the mismatch between them~\cite{Neural-correlates-of-perceptual-decision-making}. Program comprehension research describes this as top-down comprehension: programmers form a hypothesis from the intent and then check it against the code~\cite{Towards-a-theory-of-the-comprehension}.  They pick a concrete input, work out from the specification what the output must be, and only then follow the code on that input. Because the expectation forms before the code is read, the code cannot shape it. As many AI methods borrow their structure from neuroscience~\cite{Neuroscience-Inspired-AI}, this mechanism inspires our method: an LLM judge can be strengthened in a similar way, by sending a top-down expectation from the specification and accumulating its mismatch with bottom-up evidence from the code.
Hence, we propose TDM, a method that strengthens an existing judge rather than replacing it (Figure~\ref{fig:overview}). Its evidence is independent of the code by construction: specification-only agents predict what a correct program returns on chosen inputs, code-only agents trace what the program returns, and the disagreements that survive a feedback round are added to the judge's own yes/no log-odds (token probabilities as in \cite{languagemodelsmostlyknow}). All weights and sample counts are fixed in advance and never fitted to labels. This paper makes two contributions. First, we present TDM and its training-free integration into existing judges (Section~\ref{sec:method}). Second, we evaluate it against the vanilla judge, self-consistency, multi-agent judging and MCTS-Judge, which we reimplement in our artifact.(Section~\ref{sec:eval}). We ask:

\begin{itemize}[leftmargin=*, itemsep=0pt, topsep=2pt]
  \item \textbf{RQ1: Does TDM strengthen the judge at matched compute?} Yes. It improves the judge's ranking by 12–19\% on HumanEvalPack and 10–23\% on MBPP+ in Kendall’s $\tau$, significantly in 11 of 12 comparisons, while multi-agent judging and self-consistency are mostly worse than the vanilla judge.
  \item \textbf{ RQ2: How does TDM compare with MCTS-Judge?} It has higher pairwise accuracy in distinguishing correct from buggy programs for both judges on both benchmarks (+0.09 to +0.27) while MCTS-Judge uses 5.7--7.0 times more tokens, and it decides better on Qwen-7B, with no significant difference on Llama-8B.

\end{itemize}

\section{Related Work}

Previous studies proposed scoring metrics like BLEU \cite{bleu}, ROUGE \cite{ROUGE}, CodeBLEU \cite{codebleu}, RUBY \cite{ruby}, CodeBERTScore \cite{CodeBERTScore} and CodeScore \cite{CodeScore} which score generated code by its similarity to a reference solution.  Reference-free evaluation instead asks a model to decide whether code meets its intent, without running tests \cite{llm-swe-road-ahead}. ICE-Score \cite{ice-score} and CodeJudge \cite{codejudge} prompt a model to grade a program, with CodeJudge reporting Kendall's $\tau$ against execution labels, and MCTS-Judge \cite{MCTS-Judge} adds test-time search over judging subtasks. Generated tests have also been used to select code, although executing them is itself a demanding requirement \cite{Code-Ranking-with-Structure}. CodeT \cite{codet} ranks candidates by their agreement on model-written tests, and AgentCoder \cite{Agentcoder} adds a separate test-designer agent; both run the candidate. Recent execution-free work moves part of this reasoning into the model. TRAILS \cite{trails} lets a specification-only judge read input-output pairs but the pairs still come from running the code. With one model HoarePrompt \cite{HoarePrompt} reasons about a program against its specification in natural language.

Models can also trace code without running it \cite{CRUXEval, NEXT}, but such traces are unreliable \cite{CodeGlance}: about half of the coherent simulations of HumanEval programs still predict a wrong output \cite{Assessing-coherency-and-consistency}. Self-correction without an external signal tends to fail \cite{llm-cant-self-correct}, yet telling a model where a step went wrong, without giving it the answer, is enough for it to repair the step \cite{LLMs-cannot-find-reasoning-errors}. A model's yes/no probabilities give a usable judge score \cite{languagemodelsmostlyknow}, and weighting noisy sources by their reliability has a long history in maximum likelihood estimation \cite{MLE}.

MCTS-Judge \cite{MCTS-Judge} is the closest to TDM. Like TDM, it predicts expected outputs from the problem statement alone, has the judge simulate the code line by line with the output hidden, and never executes the program. We differ in four places. (1) Expectation: it stores one output per test, written by a separate model (GPT-4o), whereas TDM samples the judge model N times and keeps the agreement as a precision (p). (2) Disagreement: it does nothing after a mismatch, whereas TDM sends the input back to both sides, told only that a check disagreed and never the other side's value. (3) Aggregation: it treats a program as correct only if every simulated test passes (this rule sets the search reward), so each mismatch counts as proof of a bug, whereas TDM turns each remaining mismatch into a log-likelihood ratio from p and the tracing reliability r. (4) Role of the judge: its tests reward the search over judging steps and the verdict is a vote, with no probabilities. TDM adds the evidence to the judge’s own log-odds. To our knowledge, no prior work combines these without executing the candidate.
\vspace{-10pt}

\section{Method}
\label{sec:method}
\vspace{-5pt}
\begin{figure*}[!t]
  \centering
  \includegraphics[height=7cm,width=\textwidth]{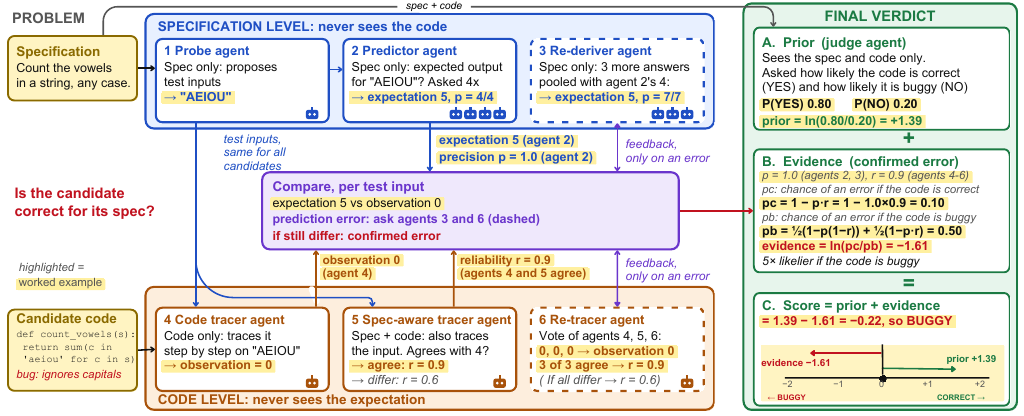}
\caption{TDM: spec-only predictions are compared with code-only traces, and mismatches are weighted by $p$ and $r$ and added to the judge agent's prior.}
  \label{fig:overview}

\end{figure*}
\subsection{Overview.} TDM is not a new judge; it is a method that strengthens an existing one. The judge's own answer to ``is this program correct?'' is kept as a prior, and TDM adds evidence the judge cannot produce alone: whether the program returns, on chosen inputs, what the specification says it should. TDM is training-free, execution free, and needs no reference solution. The design choices behind each step are discussed in the Design Choices subsection (Section~\ref{sec:Design-choices}).
\subsection{The TDM Method}
Figure \ref{fig:overview} shows TDM architecture. All agents use the same LLM prompted for different roles. The agents are numbered (1)--(6) below, in the order they act.

\textbf{Specification level.} (1) The \textbf{probe agent} proposes up to six test inputs from the specification: the documented examples first, then edge cases. (2) The \textbf{predictor agent} states, in four independent samples, the exact value a correct implementation must return for each input; the most frequent answer is the \emph{expectation}, and the share of samples agreeing with it is its \emph{precision} $p$. (3) The \textbf{re-deriver agent}, the same judge model with a different prompt, is called only when an expectation is contradicted. It is told that a check disagreed with the expectation, but \emph{not} what value the code produced, and re-derives the result step by step three times. Its answers are pooled with the predictor's samples; the most common readable answer becomes the expectation, and the share of answers that agree with it becomes the precision, so disagreement lowers the weight of the check.

\textbf{Code level.} (4) The \textbf{code tracer} simulates the candidate on each input without running it. It sees only the code, with comment lines and docstrings removed because they can state the intent \cite{On-the-Impact-of-Code-Comments}. The output it traces is the \emph{observation}, which is compared with the expectation. (5) The \textbf{spec-aware tracer} traces the same inputs while also seeing the specification. It serves as a fallback when the code tracer's reading cannot be parsed, and as a check on it: the reading is \emph{reliable} ($r = 0.9$) when both tracers agree, and less so ($r = 0.6$) otherwise. (6) The \textbf{re-tracer agent} is called only on a prediction error, i.e.\ when the observation differs from the expectation. Seeing only the code, it traces that input again, tracking every variable, loop iteration and arithmetic step; the majority of the three readings becomes the observation ($r = 0.9$ if at least two agree).

\textbf{Comparison and feedback.} Two fixed computations, not the TDM agents, set the verdict by comparing observations against expectations. When they diverge, the resulting \emph{prediction error} triggers a feedback round up to the re-deriver and down to the re-tracer. The comparison then repeats, allowing either level to self-correct while remaining blind to the other.

\textbf{Strengthening the judge.} Each prediction error contributes a log-likelihood ratio from $p$ and $r$: it has probability $1 - p\,r$ if the program is correct and is likelier if it is buggy and the input exposes the bug (probability $Q$), so matching inputs never cancel a counterexample. This evidence is added to the verdict of the \textbf{judge agent}, the log-odds $\log P(\textsc{yes}) - \log P(\textsc{no})$ (the difference between the log-probabilities the judge assigns to \textsc{yes} and \textsc{no}). The program is accepted if the sum is positive.

\subsection{Design choices}
\label{sec:Design-choices}
We chose the following settings intuitively as described below. A sensitivity analysis and further evaluation are needed to verify them, and they are part of our future work (Section~\ref{sec:conclusion}). The judge stays as a prior because it already catches what a few inputs cannot, such as structure and obvious bugs, and TDM only adds evidence to it. We keep the two sides blind to each other, since an expectation written after reading the code would drift towards it and a bug would look correct. Six probes cover the docstring examples and a few edge cases. Four predictor samples give the precision $p$ four levels, from 0.25 to 1, at low cost, and the candidates of a task share them. A second tracer that also sees the specification gives a second reading, and their agreement sets the reliability: $r = 0.9$ if they agree and $0.6$ if not. Three is the smallest majority, so the re-deriver and the re-tracer each get three readings, and only on prediction errors. One confirmed mismatch is strong evidence of a bug, while matching inputs only show that the bug was not reached. So we sum over the errors alone and average only when there are none. The constants $r$ and $Q = 0.5$ are round values fixed in advance.

\section{Evaluation}
\label{sec:eval}

\subsection{Design}

\textbf{Benchmarks.} We use two benchmarks whose labels come from their test executions: (1) HumanEvalPack \cite{HumanEval-pack} which  pairs each canonical solution with a manually injected bug usually in one line in six programming languages (total of 984 programs). We evaluate the benchmark programs to test how our method reacts to injected buggy codes that are very similar to their correct codes. (2) MBPP+ \cite{mbpp+} where we judge 418 python programs generated by Qwen2.5-1.5B-Instruct for 209 tasks each have a pair of correct and buggy programs. However, judges do not execute  programs, labels are joined only after all verdicts are frozen for performance evaluation. \textbf{Judges and Comparison.} We run all judges on 2 different families: Qwen2.5-Coder-7B and Llama-3.1-8B. We compare against (1) Vanilla judging where the judge is asked whether the program is correct and scores P(Yes)-P(No). (2) Self consistency judging samples independent reviews of the program where each is performing vanilla judging and then the scores are averaged. (3) Multi-agent judging uses six LLM agents: a tracer simulates the program on a few inputs, an inspector checks the boundary rules, three reviewers that look for bugs and an arbiter gives the verdicts from other agents' notes; scores are averaged over four runs (five on MBPP+). (4) MCTS-Judge~\cite{MCTS-Judge} writes tests from the specification, simulates the program on each and searches over judging subtasks before voting; no code is released, so we reimplement it from the paper with the same judge model and its own settings. To account for a fair comparison, model tokens were raised per benchmark until each baseline generated at least as many tokens per program as TDM; MCTS-Judge is not budget-matched: it keeps its own settings.
\textbf{Metrics.} We report two correlations with execution labels where 0 means chance: Kendall's $\tau$ for ranking following CodeJudge \cite{codejudge} and Matthews correlation coefficient (MCC) for accept/reject decision where P(correct) $>$ 0.5 due to its robustness to class imbalance and bias \cite{mcc}. As MCTS-Judge returns a binary verdict, we also report pairwise accuracy: the fraction of correct--buggy pairs of one problem (984 in HumanEvalPack, 209 in MBPP+) in which the judge scores the correct program higher, with ties counting half; a binary verdict therefore scores at most its balanced accuracy.

\subsection{Results}

\begin{figure*}[t]
  \centering
  \includegraphics[height=7cm, width=\textwidth]{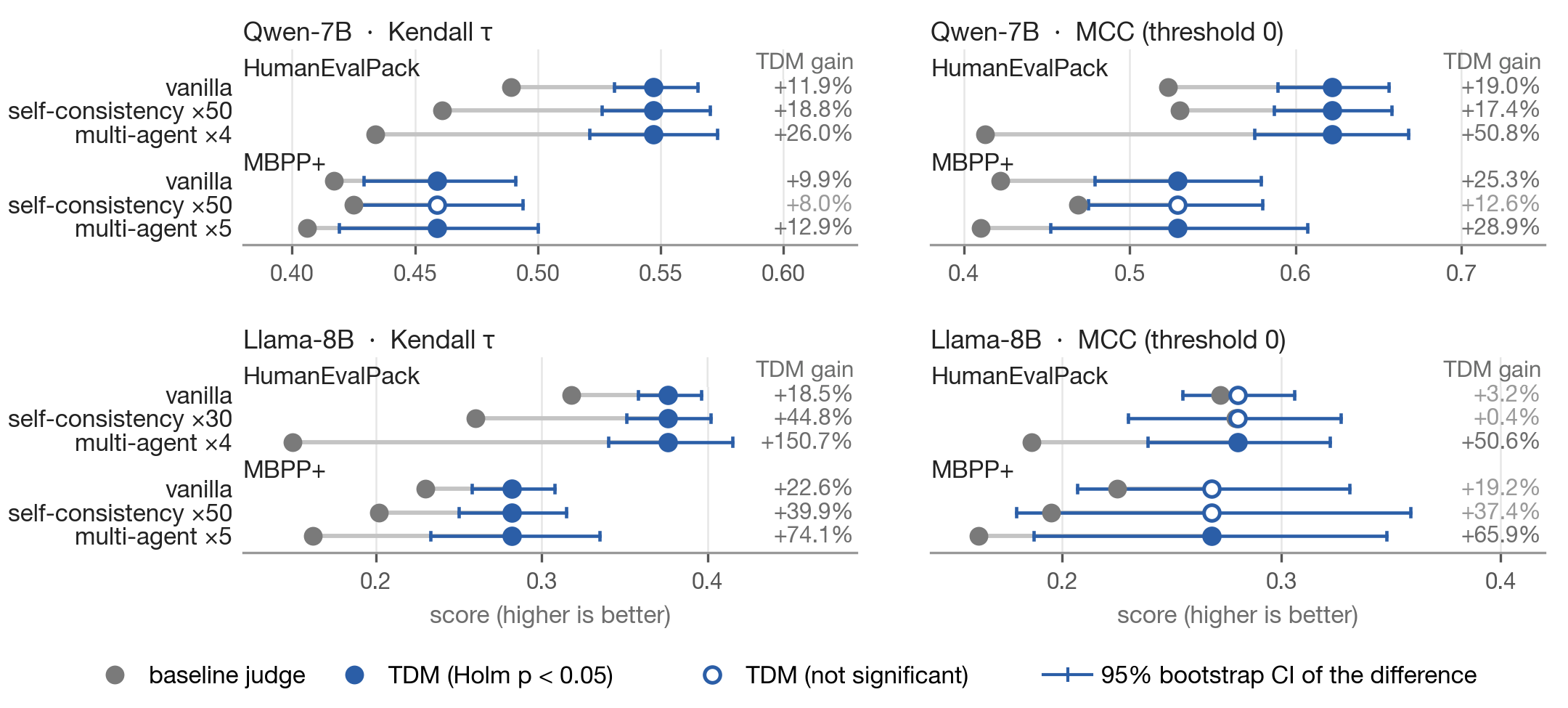}
\caption{\textbf{RQ1: TDM against each baseline.} Grey: baseline; blue: TDM. ×$N$: $N$ samples or runs, chosen so the baseline uses at least TDM's tokens. Whisker: 95\% bootstrap CI of the difference. Filled dot: significant after Holm correction; hollow: not. Right margin: TDM's relative gain.}
  \label{fig:rq1}

\end{figure*}

\textbf{RQ1: Does top-down evidence improve LLM code judges?} Figure~\ref{fig:rq1} shows that adding TDM improves the judge's ranking in all four model--benchmark settings: over vanilla judging, Kendall's $\tau$ rises by 11.9--18.5\% on HumanEvalPack and 9.9--22.6\% on MBPP+, and 11 of 12 gains over the baselines are significant (all but self-consistency with Qwen-7B on MBPP+). At the same token budget, multi-agent judging ranks worse than a vanilla call in all four and self-consistency in three. Decisions improve for Qwen-7B: MCC rises by 17.4--50.8\% on HumanEvalPack (all significant) and is higher on MBPP+, significantly against vanilla and multi-agent judging. Llama-8B marks the limit of a fixed threshold: its vanilla judge accepts only 18\% of programs although half are correct, so its MCC gains are significant only against multi-agent judging.

\begin{figure}[t]
  \centering
  \includegraphics[ width=\columnwidth]{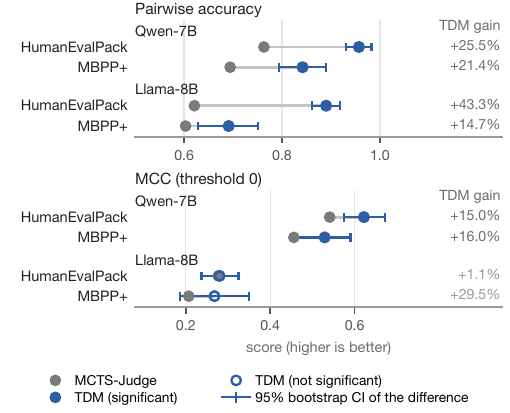}
\caption{\textbf{RQ2: TDM against MCTS-Judge.} Grey: MCTS-Judge; blue: TDM. Whisker: 95\% bootstrap CI. Filled dot: significant (Holm); hollow: not. Right: TDM's gain.}
  \label{fig:rq2}

\end{figure}

\textbf{RQ2: How does TDM compare with MCTS-Judge?} Figure~\ref{fig:rq2} shows that TDM has higher pairwise accuracy in distinguishing correct from buggy programs in all four settings (+0.09 to +0.27), and all four 95\% intervals of the difference exclude zero. Part of the gap is resolution: a binary verdict leaves many pairs tied, whereas TDM's score is graded. TDM also has the higher MCC in all four settings. The gain is significant only for Qwen-7B; for Llama-8B the two are not significantly different. MCTS-Judge consumes 5.7--7.0 times TDM's tokens and 5.7--7.1 times its LLM calls.

\begin{summarybox}
\textbf{Summary:} (1) Adding TDM to an LLM judge improves its ranking over the judge alone, self-consistency and multi-agent judging at matched generation tokens. (2) Against MCTS-Judge, TDM has higher pairwise accuracy in all four settings and decides better on Qwen-7B, using about one sixth of its tokens.
\end{summarybox}

\section{Discussion}
\label{sec:discussion}

A judge that reads a program alone has one source of information which is the impression of the code. In addition to that, TDM asks the judge what the specification demands on a concrete input, traces the program on that input, and compares the two. MCTS-Judge also simulates the code but turns each mismatch into a vote. TDM weights a mismatch by the model's confidence in its expectation, re-examines a contradiction before considering it a bug and keeps the judge's own verdict in the sum, and it ranks better at a sixth of the tokens (RQ2). Ablations are needed to tell which component matters. TDM exposes only bugs that a probed input reaches. Decisions also depend on the judge's calibration. A better judge would benefit directly, since TDM adds to its verdict instead of replacing it.

\section{Limitations and Threats to Validity}
\label{sec:limitations}
HumanEvalPack builds on HumanEval, which models may have seen in training, and TDM’s first probes are the docstring examples, which a model may also remember. Its bugs are synthetic and usually one line, which favours bug types that change a returned value. The MBPP+ candidates come from one small generator (Qwen2.5-1.5B-Instruct). MCTS-Judge is our reimplementation, as its authors released no code. We report a single run per setting and one prompt per agent, and only function-level programs. A noisy expectation or trace can make TDM reject a correct program. Closed-source judges and larger models are untested.

\section{Conclusion and Future Work}
\label{sec:conclusion}
We presented TDM, a method that strengthens an existing LLM judge instead of replacing it. It asks the judge what the specification demands on concrete inputs, traces the program on the same inputs, re-examines every disagreement, and adds the weighted result to the judge's own verdict. On HumanEvalPack and MBPP+ it improves the ranking of two 7--8B judges and, in our experiments, does better than multi-agent judging and self-consistency. Against MCTS-Judge, the closest execution-free judge to ours, it ranks the correct program above the buggy one more often in all four settings with about one sixth of the tokens. In future work we will evaluate TDM on more benchmarks, with larger and closed-source judges to study its generalization, and with agents from a different model family than the judge. We also plan component ablations and a sensitivity analysis over our design choices.

\bibliographystyle{IEEEtran}
\bibliography{refs}
\end{document}